\documentclass[a4paper,onecolumn,unpublished]{quantumarticle}
\pdfoutput=1
\usepackage[T1]{fontenc}
\DeclareFontSeriesDefault[rm]{bf}{b}
\makeatletter\let\@makecaption\@undefined\makeatother
\usepackage{amsmath,amssymb,mathtools,graphicx,xcolor,ragged2e}
\usepackage[numbers,sort&compress]{natbib}
\usepackage{hyperref}
\definecolor{plum}{HTML}{69238A}
\hypersetup{colorlinks=true,linkcolor=plum,citecolor=plum,urlcolor=plum}
\DeclarePairedDelimiter{\ket}{\lvert}{\rangle}

\newcommand{\spread}[1]{\par\medskip\noindent\begin{minipage}{\linewidth}
#1
\end{minipage}\par\medskip}
\newcommand{\code}[1]{\texttt{#1}}

\title{Efficient spatial access to the surface code Hadamard and \texorpdfstring{$Y$}{Y} basis}
\author{Yiming Zhang}
\email{zhangyiming21@mail.ustc.edu.cn}
\affiliation{Hefei National Research Center for Physical Sciences at the Microscale and School of Physical Sciences, University of Science and Technology of China}
\affiliation{Shanghai Research Center for Quantum Science and CAS Center for Excellence in Quantum Information and Quantum Physics, University of Science and Technology of China}

\begin{document}
\maketitle
\makeatletter\hypersetup{pdftitle={\@title},pdfauthor={Yiming Zhang}}\makeatother
\captionsetup{hypcap=false}
\fontfamily{cmr}\selectfont
\begin{abstract}
In topological spacetime diagrams, surface-code Clifford computations can be rotated freely between space and time to trade circuit depth for qubit footprint. At the physical circuit level, however, this symmetry has been obstructed by the lack of efficient circuit constructions for spatial Hadamard pipes and spatial $Y$-basis blocks. At code distance $d$, we construct circuits that implement the spatial Hadamard pipe in place without additional overhead and realize the spatial $Y$-basis block in a $d \times d \times d$ spacetime volume. We use Monte Carlo sampling to benchmark the performance of both constructions under circuit-level noise. Together, these primitives make full Clifford spacetime symmetry practical in physical surface-code circuits at low overhead, giving lattice-surgery compilers more freedom to orient operations across space and time.
\end{abstract}
\clubpenalty=10000
\widowpenalty=10000
\brokenpenalty=10000

\begin{quote}
\textbf{Data availability}\enspace\emph{The \href{https://github.com/inmzhang/bloq}{Bloq} compiler~\cite{bloqrepo} implements these circuits. The \href{https://github.com/inmzhang/surface-code-spatial-y-paper}{paper repository} contains the scripts, data and circuits needed to reproduce the results.}
\end{quote}

\section{Introduction}

At the logical level, a surface-code computation can be described as a 3D topological spacetime diagram of boundaries and defects~\cite{debeaudrap2020zx,bombin2023logical}. In this picture, Clifford computations exhibit full spacetime symmetry, allowing logical wires and blocks to be rotated freely between temporal and spatial axes. This symmetry is widely exploited in surface-code compilation to trade circuit depth for spatial footprint~\cite{tan2024lassynth}. Compiling a spacetime representation down to a fault-tolerant physical circuit, however, requires an efficient circuit for every topological block and pipe in the diagram.

In this paper, we consider physical circuit constructions for 2D nearest-neighbor superconducting hardware and emphasize modular integration into large-scale lattice-surgery compilation~\cite{horsman2012surface}, which imposes additional constraints on patch layouts and circuit design. Each distance-$d$ patch occupies a bounding box of $d \times d$ data qubits and its boundary check ancillas, separated from adjacent patches by a single shared data column or row (Fig.~\ref{fig:rotation}A). Under \emph{fixed-bulk patch alignment}, the top-left bulk stabilizer of every patch is a $Z$ check, even when the boundary types differ. This patch alignment convention trades spatial Hadamard complexity for uniform spatial junction circuits~\cite{kishony2026diagonal,suau2026tqec}. We further require every circuit to remain matchable~\cite{higgott2025sparse}. Within this setting, \emph{spatial Hadamard pipes} and \emph{spatial $Y$-basis blocks} (Fig.~\ref{fig:rotation}C) still lack efficient circuit constructions in the literature.

\spread{%
  {\centering
   \includegraphics[width=1\linewidth]{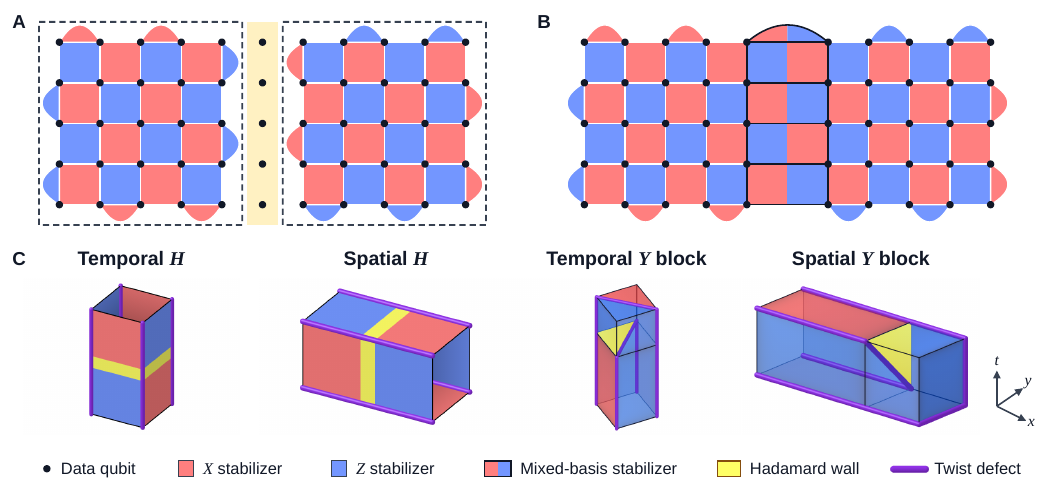}\par}
  \captionof{figure}{\ignorespaces
Two distance-$5$ patches with fixed-bulk patch alignment (A) and the domain wall joining them (B). Panel C shows temporal $H$, spatial $H$, a temporal $Y$-basis block, and a spatial $Y$-basis block, from left to right. Unlike a direct rotation of the temporal $Y$-basis block, the spatial $Y$-basis block routes its outer twist line along the right boundary rim, similar to the topological diagram in Ref.~\cite{hirai2026spacetime}.}\label{fig:rotation}}

A spatial Hadamard pipe acts as a spatial domain wall that exchanges $X$ and $Z$ excitations across it, swapping the logical $X$ and $Z$ bases between neighboring patches~\cite{bombin2023logical}. Mixed-basis stabilizer measurements are commonly used for constructing the wall (Fig.~\ref{fig:rotation}B)~\cite{geher2024hadamard}. However, designing efficient physical circuits to measure these extended mixed-basis stabilizers under fixed-bulk patch alignment is nontrivial. Cat-state ancilla constructions are widely used for extended stabilizer measurements in previous literature~\cite{chamberland2022twist,suau2026tqec,kishony2026diagonal}, but existing constructions either suffer from degraded circuit fault distance~\cite{suau2026tqec} or require a hypergraph or flag-aware decoder beyond plain minimum-weight perfect matching (MWPM)~\cite{kishony2026diagonal,zhang2026bsd}. This paper builds circuits for these extended mixed-basis stabilizers that preserve the full circuit fault distance and stay matchable, achieving logical error rates similar to those of regular spatial pipes.

A temporal $Y$-basis block uses a pair of diagonal twist lines to implement logical $Y$-basis initialization or measurement~\cite{gidney2024ybasis}. Rotating this twist-line fusion by $90^\circ$ in spacetime yields a spatial $Y$-basis block (Fig.~\ref{fig:rotation}C). At a $Z$-basis split, a spatial $Y$-basis block exchanges the logical $X$ and $Y$ strings in spacetime while leaving the logical $Z$ string unchanged. This implements a logical $S$ gate up to a Pauli frame~\cite{gidney2024ybasis,hirai2026spacetime} and generalizes to multi-qubit $\pi/2$ phase gadgets~\cite{cowtan2020phase}. At the circuit level, Hirai et al.~\cite{hirai2026spacetime} recently proposed a $d \times d \times d$ spatial $Y$-basis block construction. However, their circuits either rely on nonlocal gates or place local swap-based interactions outside the patch bounding box under fixed-bulk patch alignment, and they achieve a reduced circuit fault distance at most $d-1$. In this work, we build a $d \times d \times d$ spatial $Y$-basis block that meets all three constraints and preserves the full circuit fault distance.

The paper proceeds as follows. In Section~\ref{sec:h}, we explain the circuits for constructing the spatial Hadamard pipe and its extension to multi-pipe corner junctions. In Section~\ref{sec:y}, we build on the extended mixed-basis stabilizers to construct the spatial $Y$-basis block. In Section~\ref{sec:distance}, we benchmark our circuits under circuit-level noise and compare them against baseline constructions. Finally, in Section~\ref{sec:outlook}, we summarize our results and discuss directions for future work.

\section{Spatial Hadamard pipe}\label{sec:h}

\begin{figure}[p]
  \centering
  \makebox[\linewidth]{%
    \includegraphics[width=.91\paperwidth]{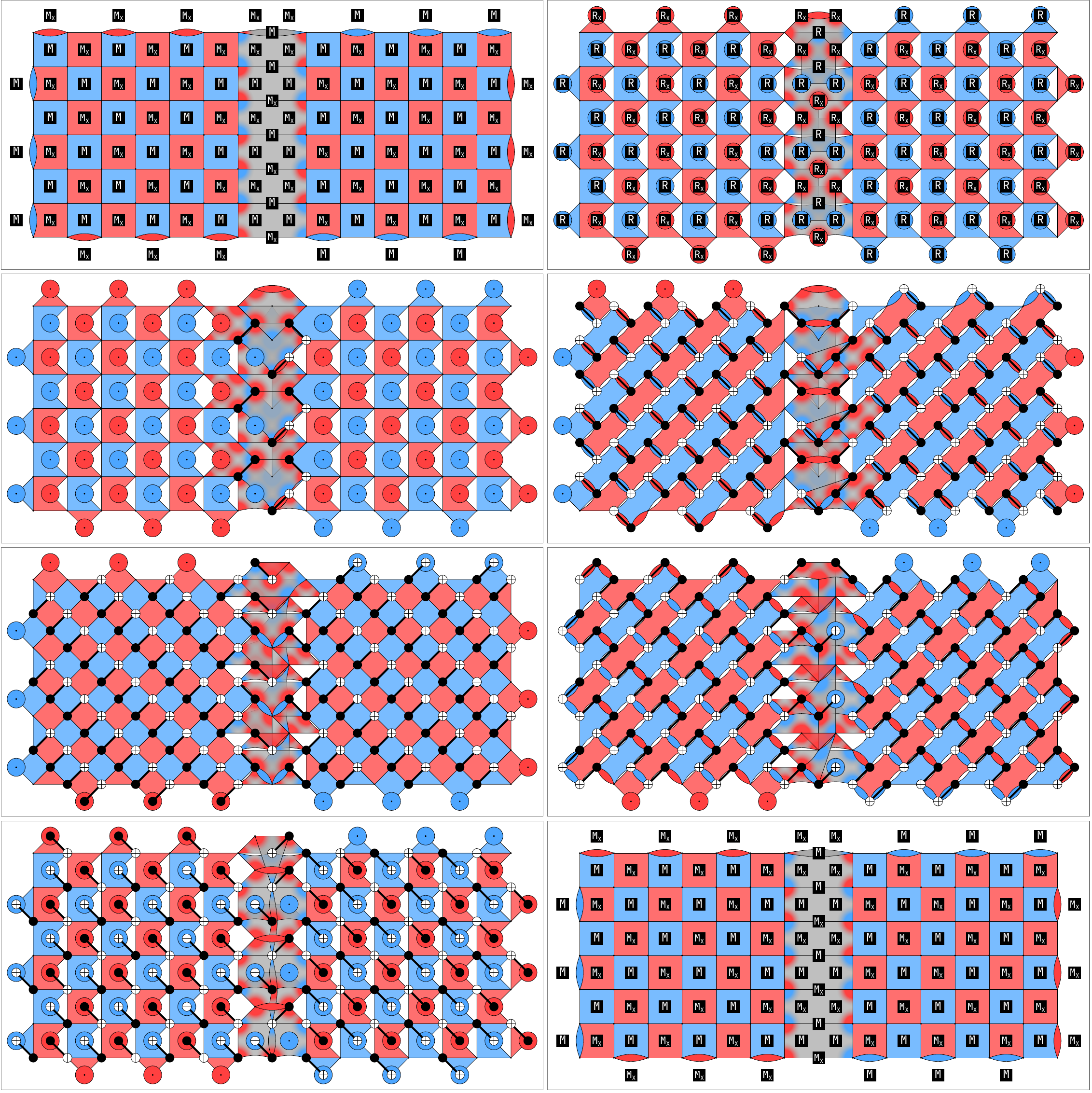}}\par
  \caption{\ignorespaces
The detector slice diagram~\cite{gidney2021stim} for a single round of a spatial Hadamard pipe. A distance-$d$ spatial Hadamard pipe runs $d$ such rounds.}\label{fig:pipe}
\end{figure}

Following Refs.~\cite{chamberland2022twist,kishony2026diagonal}, we use two flanking check ancillas, termed \emph{arms} ($a_0$ and $a_1$), together with a single middle-column data qubit acting as a \emph{link} ($\ell$) to form a three-qubit cat state for measuring each extended mixed-basis stabilizer (Fig.~\ref{fig:gadgets}A). We observe that along the domain wall, some arm hook errors degrade the code distance while others do not, and we construct an alternating measurement pattern that uses flags only to catch the dangerous hook errors while leaving the safe checks unflagged for greater scheduling flexibility. Specifically, a vertical two-qubit hook from an arm is dangerous only when its two data qubits lie along a logical string of the same Pauli basis~\cite{tomita2014low,chamberland2026patchwork}. Because the check bases alternate along the wall, only every other weight-four check is hook-dangerous, whereas the alternating weight-four checks and the top weight-two check are hook-safe. Using flagged stars on every wall check would overconstrain shared wall data qubits within five layers and force distance-halving vertical hooks onto adjacent bulk checks. Alternating a \emph{flagged star} on the hook-dangerous checks with an unflagged \emph{parity meter} on the hook-safe checks (Fig.~\ref{fig:gadgets}A) resolves this gate-ordering conflict so that all domain-wall and bulk checks fit into five two-qubit gate layers per round while preserving full circuit fault distance (Fig.~\ref{fig:pipe}).

\spread{%
  {\centering
   \includegraphics[width=1\linewidth]{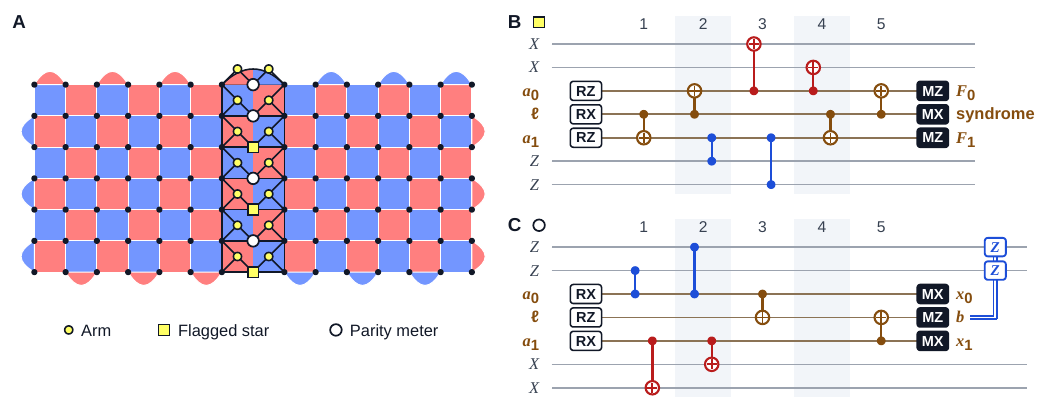}\par}
  \captionof{figure}{\ignorespaces
A distance-$7$ spatial Hadamard pipe (A) and the circuits for its flagged star (B) and parity meter (C).}\label{fig:gadgets}}

On each hook-dangerous extended check, the flagged star~\cite{chao2018quantum} prepares a three-qubit cat state with two CNOTs, measures the data-qubit parity with the two arms, and then uncomputes the cat state before measuring the link in the $X$ basis as the syndrome bit and the two arms in the $Z$ basis as hook flags (Fig.~\ref{fig:gadgets}B). Without noise, a flag outcome $F$ can itself define a detector. However, doing so introduces weight-three hyperedges in the detector error model. Specifically, let $D_{W,1}$ and $D_{W,2}$ denote the two neighboring domain-wall detectors touching the arm's first and second visited data qubits, and let $D_I$ denote the adjacent interior bulk detector sharing both data qubits. A full two-qubit hook on the arm cancels on $D_I$ and flips the detector triple $\{F, D_{W,1}, D_{W,2}\}$, while a single-qubit partial hook reaching only the second visited data qubit flips $\{F, D_{W,2}, D_I\}$. We eliminate both hyperedges through \emph{flag folding}, which folds $F$ into the domain-wall comparison $D_{W,2}$ touching the arm's second visited data site as $D_{W,2}' = D_{W,2} \oplus F$. Under this rewritten detector basis, every dangerous pure hook reduces to a weight-two graphlike edge while remaining correlated arm-$Y$ faults decompose strictly into graphlike edges, keeping the detector error model matchable.

Unlike the flagged star, the parity meter on each hook-safe extended check does not prepare a cat state at the beginning of the round (Fig.~\ref{fig:gadgets}C). Instead, the two arms $a_0$ and $a_1$ are initialized independently in $\ket{+}$ and couple directly to their respective data pairs in layers $1$ and $2$, before either neighboring check visits the shared sites. This keeps the two detection events from a link readout error in the same round. At the top of the wall, both arms visit their single data qubit in layer $4$. The link qubit $\ell$ measures their joint $Z$-basis parity $Z_{a_0} Z_{a_1}$ with outcome $b$. This parity projection fuses the two arms so that neither two-qubit data operator is measured individually, and the extended stabilizer syndrome is the parity $x_0 \oplus x_1$ of the two arm $X$-basis readouts. Meanwhile, the link measurement outcome $b$ introduces a Pauli byproduct operator on one arm's data qubits, which we compensate using inline Pauli feedback conditioned on $b$ (Fig.~\ref{fig:gadgets}C). Propagating this feedback through the circuit flips the sign of any overlapping stabilizer readout in that round and folds directly into detector and logical observable definitions at no physical gate cost.

\begin{figure}[p]
  \centering
  \makebox[\linewidth]{%
    \includegraphics[width=.91\paperwidth]{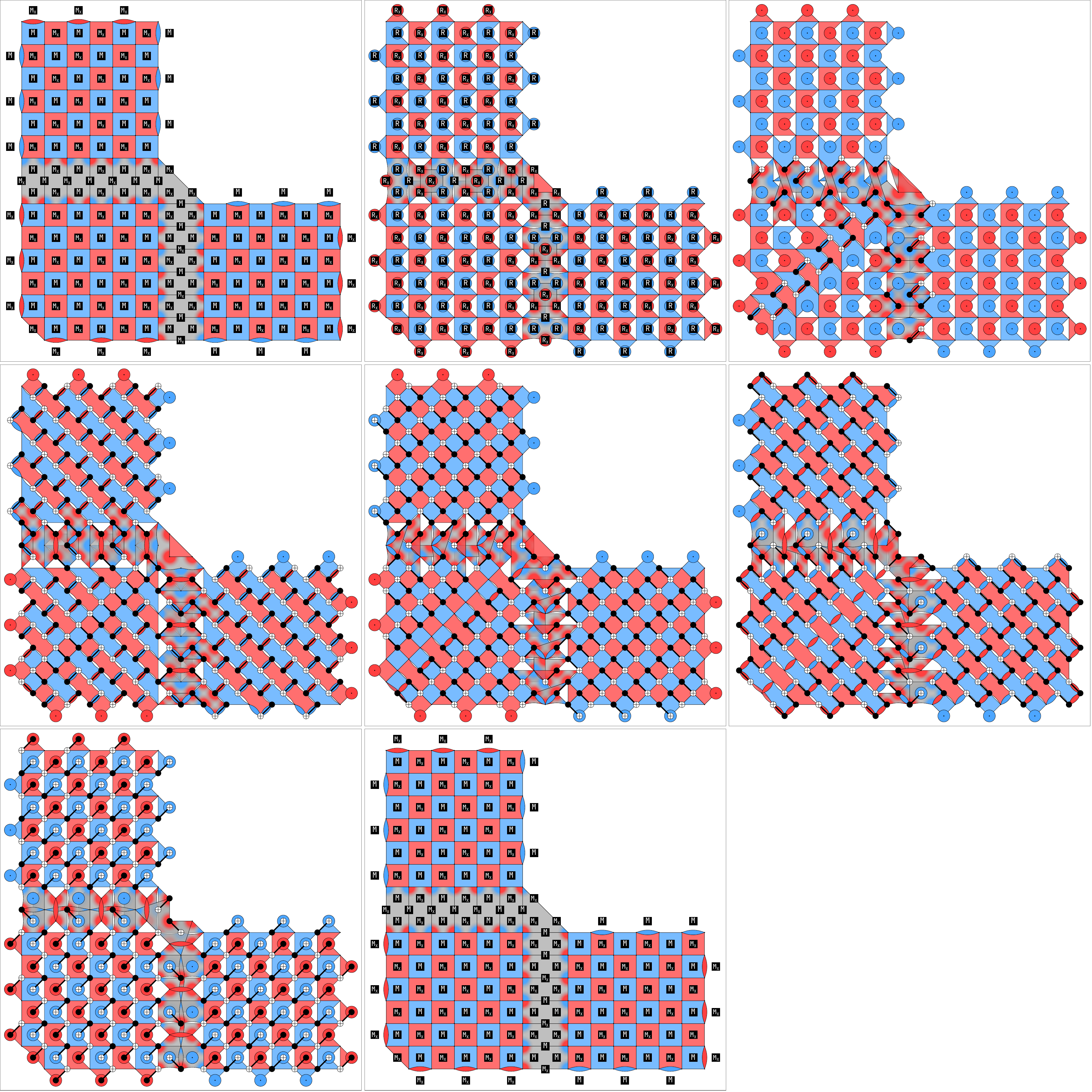}}\par
  \caption{\ignorespaces
The detector slice diagram~\cite{gidney2021stim} for a single round of a spatial junction with two spatial Hadamard pipes. A distance-$d$ spatial junction runs $d$ such rounds. We deliberately leave the two Hadamard pipes uncancelled here to display this minimal nontrivial corner construction.}\label{fig:corner}
\end{figure}
\clearpage

Our construction extends to spatial junctions where multiple spatial Hadamard pipes connect to a shared hub patch. In practical surface-code computations, applying the Hadamard conjugation rule~\cite{coecke2011interacting,debeaudrap2020zx} can always reduce the number of Hadamard pipes connected to any patch to at most two. Opposite pipes do not touch, leaving a spatial junction connected to two perpendicular spatial Hadamard pipes as the only nontrivial case requiring special attention. Depending on the boundary orientation of the hub patch, the two perpendicular walls either end separately or merge at the inside corner into a single weight-three mixed-basis stabilizer spanning all three patches (Fig.~\ref{fig:corner}). Measuring pairwise products separately at the corner would anticommute with adjacent stabilizers rather than extracting only the joint three-branch check. Instead, we generalize the parity meter to a tree-structured parity meter that couples three corner arms through two inward link qubits on the shared-column corner sites, where the parity of the three arm $X$-basis outcomes yields the corner stabilizer syndrome and the two link $Z$-basis outcomes specify inline Pauli feedback on the outer arms.

\section{Spatial \texorpdfstring{$Y$}{Y}-basis block}\label{sec:y}

We now construct circuits realizing the topological diagram of the spatial $Y$-basis block in Fig.~\ref{fig:rotation}C~\cite{hirai2026spacetime}. In that diagram, a triangular Hadamard domain wall on the spatial interface terminates along a diagonal twist line descending across $d$ rounds, while a companion twist line runs along the outer boundary rim of the $d \times d \times d$ block. Because terminating a Hadamard domain wall in the bulk creates a twist defect~\cite{bombin2010topological}, we implement this diagonal twist line by reusing the extended mixed-basis stabilizer circuits of Section~\ref{sec:h} and growing the domain wall along the interface by one check per round. We construct the circuit for one spatial direction and obtain the other orientations by spatial rotation or reflection, using the time-reversed circuit for opposite-facing blocks~\cite{gidney2024ybasis}.

\begin{figure}[p]
  \centering
  \makebox[\linewidth]{%
    \includegraphics[width=.88\paperwidth]{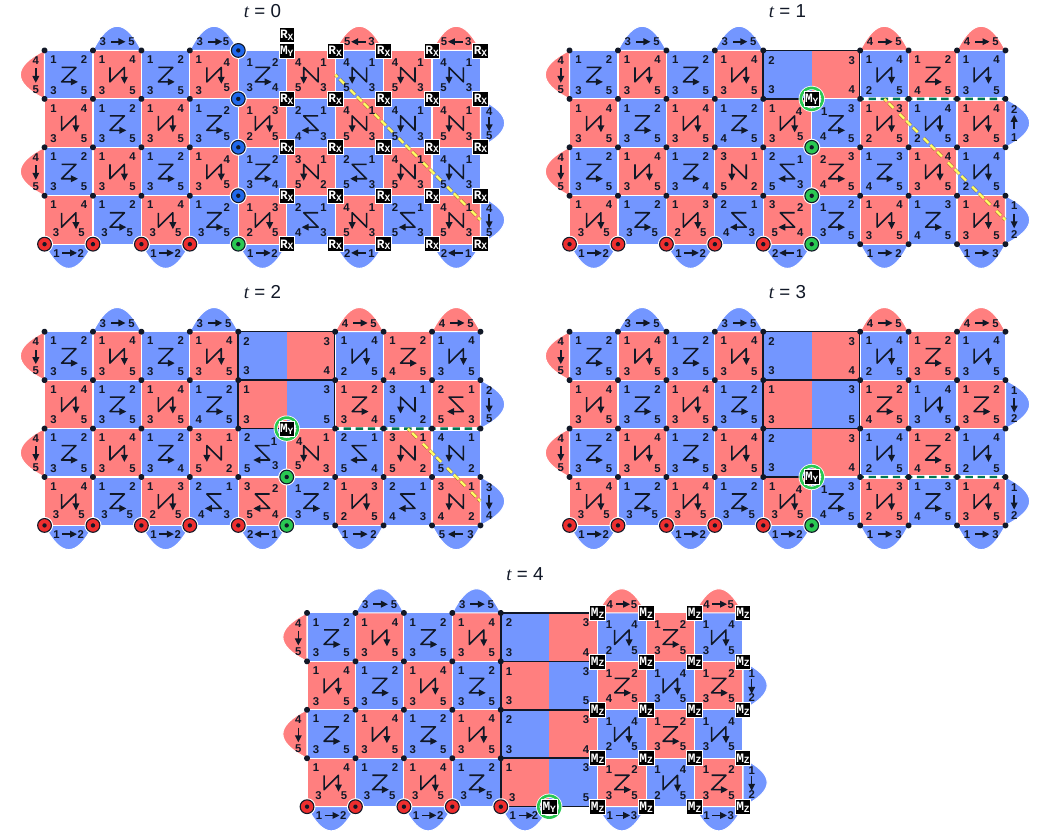}}\par
  \caption{\ignorespaces
Gate layers in the five rounds of a distance-$5$ spatial $Y$-basis block. The green line moves down one row per round while the yellow diagonal stays fixed. Colored circles track a logical $Y_L$ operator evolving into $X_L$, with red denoting $X$, green denoting $Y$, blue denoting $Z$, and green rings marking the $Y$ terms retired by $M_Y$.}\label{fig:patch}
\end{figure}

\begin{figure}[p]
  \centering
  \makebox[\linewidth]{%
    \includegraphics[width=.91\paperwidth]{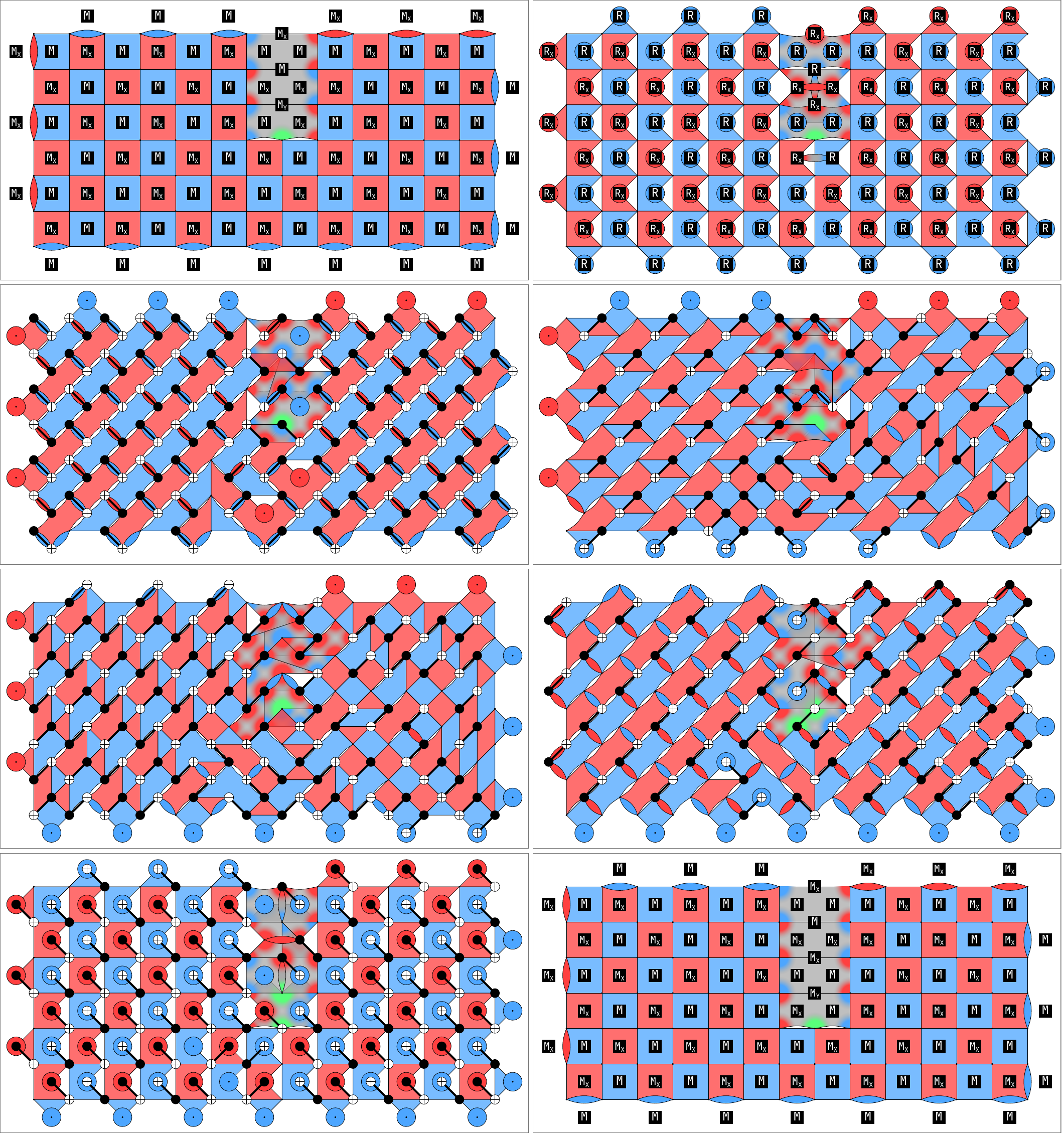}}\par
  \caption{\ignorespaces
Detector slices for one round of a distance-$7$ spatial $Y$-basis block.}\label{fig:transit}
\end{figure}

In the first round (Fig.~\ref{fig:patch}), we initialize the $d^2$ extension data qubits across the shared column and adjacent patch in $\ket{+}$ with an $X$ top boundary and $Z$ right and bottom boundaries. Over $d$ rounds, we measure one interface data qubit per round from top to bottom in the $Y$ basis, reusing each of the first $d-1$ measured sites as a link qubit in the next round to extend the Section~\ref{sec:h} domain wall downward (Fig.~\ref{fig:transit}). At the twist tip, multiplying the straddling mixed arm check $W$ by that round's $Y$ readout forms the five-qubit twist stabilizer $WY$. Measuring the remaining $d(d-1)$ extension data qubits in the $Z$ basis in the final round closes the block.

To prevent hook errors from creating low-weight logical errors in spacetime, we divide the extension bulk into three hook-orientation regions separated by the moving green line and the fixed yellow diagonal in Fig.~\ref{fig:patch}, while checks immediately adjacent to the unmeasured interface adapt locally to the moving twist and extended checks. Above the green line, checks sit behind the Hadamard domain wall where $X$ and $Z$ exchange roles, so both $X$ and $Z$ hook orientations flip relative to the host to stay perpendicular to logical strings crossing the wall. Ahead of the wall, the fixed yellow diagonal bisects the bottom-right corner where the extension's bottom and right $Z$ boundaries meet. Below the yellow diagonal, closer to the bottom $Z$ boundary, checks retain the same hook orientations as the host patch. In the wedge between the yellow diagonal and the green line, closer to the right $Z$ boundary, $Z$ hooks flip early while $X$ hooks keep the host orientation, preventing $Z$ hooks from forming shortcuts between the descending twist line and the right $Z$ boundary. We also assign the five two-qubit gate layers so that critical hooks near the interface and moving twist have both data-qubit errors detected in the same round, preventing a single hook fault from jumping diagonally in space and time into a low-weight shortcut.

Figure~\ref{fig:patch} also illustrates how a logical $Y_L$ operator on the host patch evolves into $X_L$ across the $d$ rounds. During the first round, multiplying by the $X$ stabilizers introduced by the $X$-basis resets on the shared interface column and the straddling first-round $Z$ checks shifts the vertical $Z_L$ component onto the interface column as $Y$ operators, leaving $X_L$ along the bottom of the host. Each round's interface $Y$-basis measurement then retires one $Y$ term from top to bottom until only $X_L$ remains on the host patch.

\clearpage
\section{Numerical benchmarks}\label{sec:distance}

We simulate all circuits under the standard uniform depolarizing noise model, where one- and two-qubit gates and idle active qubits undergo depolarizing noise and resets and measurements flip with the same probability. Our spatial Hadamard pipe and spatial $Y$-basis block constructions are implemented directly in the \code{Bloq} compiler framework~\cite{bloqrepo}, where every benchmarked logical computation is constructed as a block graph and compiled into a \code{Stim} circuit~\cite{gidney2021stim}. We use \code{Stim} to simulate the circuits and decode with \code{PyMatching}~\cite{higgott2025sparse}.

For all benchmarked circuits, we use \code{Stim}~\cite{gidney2021stim} to search for the shortest graphlike logical error on the decomposed detector error model and \code{TropiDist}~\cite{cheng2026tropidist} to certify the exact circuit fault distance on the raw undecomposed error model. Every benchmarked construction without a temporal $Y$-basis block preserves both the full graphlike distance and the full exact circuit distance $d$. Circuits incorporating a temporal $Y$-basis block~\cite{gidney2024ybasis} have a reduced exact fault distance, yet maintain full effective distance in our numerical simulations.

Because our spatial Hadamard pipes and spatial $Y$-basis blocks use five two-qubit gate layers per syndrome-extraction round, any logical blocks executed concurrently in the same lattice-surgery layer must also run on a five-layer cycle for hardware synchronization~\cite{maurya2025synchronization}. This is not an issue for practical surface-code computation because large-scale programs frequently use other logical blocks that already require five layers, such as spatial junctions under fixed-bulk patch alignment~\cite{suau2026tqec,bloqrepo}. In our comparisons, we therefore also include a \emph{padded} variant that adds an idle layer per round to native four-layer baseline circuits for fairness.

\begin{figure}[p]
  \centering
  \makebox[\linewidth]{%
    \includegraphics[width=.90\paperwidth]{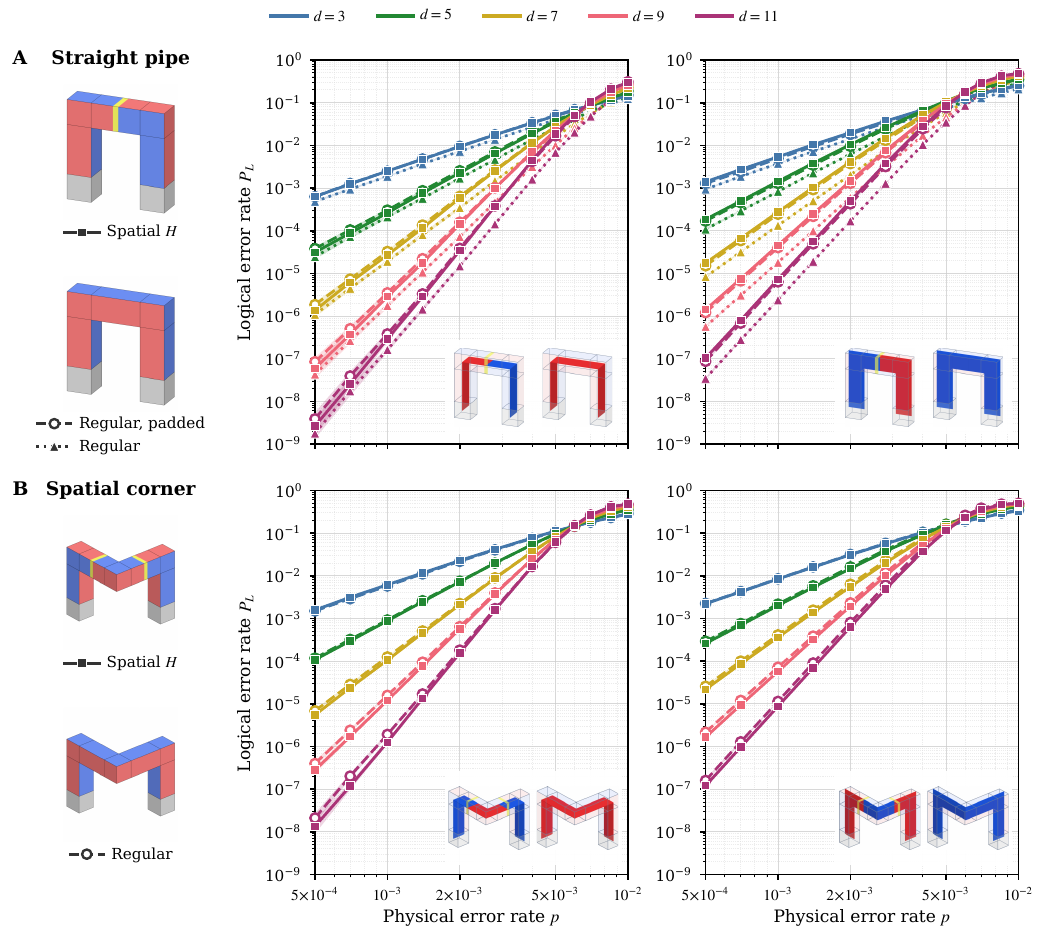}}\par
  \caption{\ignorespaces
Logical error rates for a straight spatial Hadamard pipe (A) and a spatial corner junction with two perpendicular spatial Hadamard pipes (B) compared against regular baselines. Insets show the measured correlation surfaces for the Hadamard and regular layouts from left to right, with red denoting $X$ and blue denoting $Z$. Shading marks binomial rates within a factor of 1000 of maximum likelihood~\cite{zhang2026bsd}.}\label{fig:hplot}
\end{figure}

Figure~\ref{fig:hplot} benchmarks a straight spatial Hadamard pipe (Fig.~\ref{fig:hplot}A) and a spatial corner junction connected to two perpendicular spatial Hadamard pipes (Fig.~\ref{fig:hplot}B), each connecting bottom input ports across a single lattice-surgery layer so that each correlation surface shares the same footprint as its regular counterpart. Both spatial Hadamard circuits exhibit the same sub-threshold error-suppression slope as their regular counterparts, meaning they maintain the same effective circuit distance. Compared against the five-layer regular baselines, our spatial Hadamard constructions achieve nearly identical or even slightly lower logical error rates on both observables.

\begin{figure}[p]
  \centering
  \makebox[\linewidth]{%
    \includegraphics[width=.86\paperwidth]{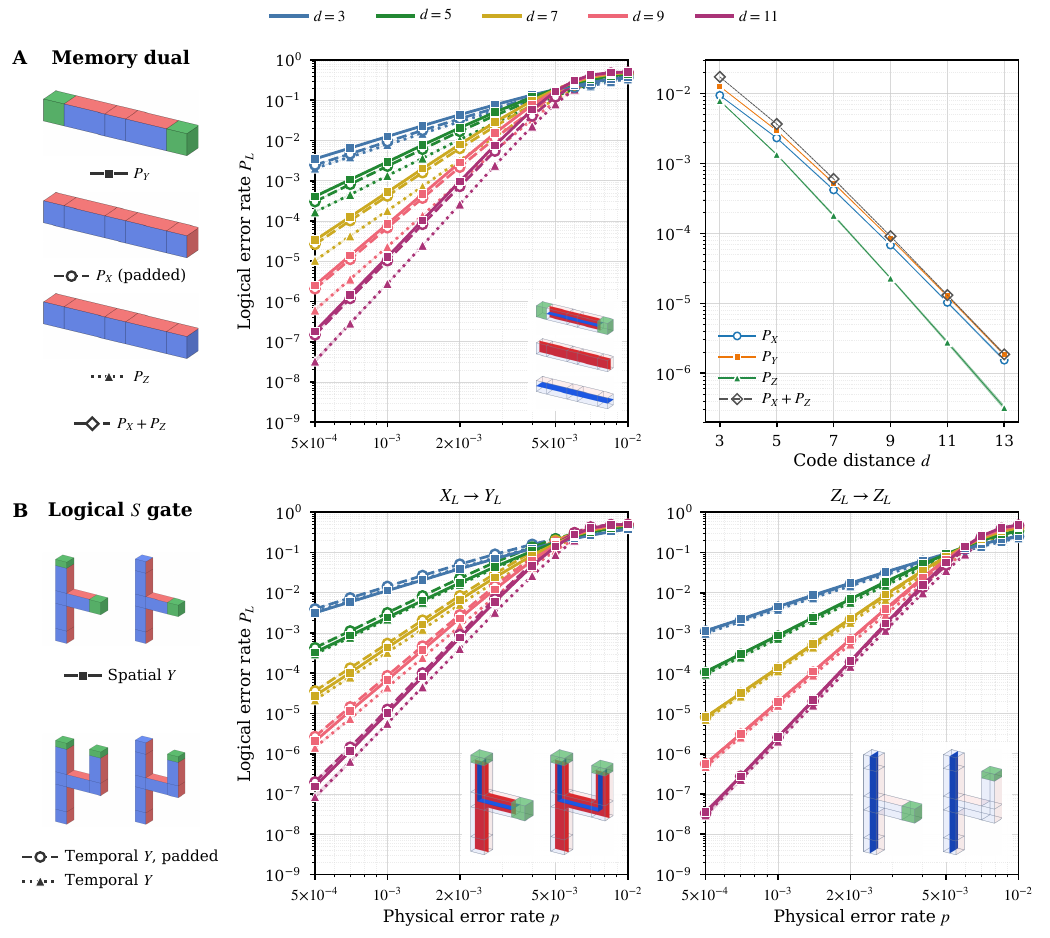}}\par
  \caption{\ignorespaces
Logical error rates for a spacelike $Y$-basis memory compared against its $X$- and $Z$-basis counterparts, with distance scaling at $p = 10^{-3}$ on the right (A), and a logical $S$ gate on $X_L \to Y_L$ and $Z_L \to Z_L$ compared against temporal $Y$-basis baselines (B). Insets show the measured correlation surfaces from top to bottom in (A) and for the spatial and temporal layouts from left to right in (B), with red denoting $X$, blue denoting $Z$, and green denoting $Y$-basis blocks. Shading marks rates within a factor of 1000 of maximum likelihood~\cite{zhang2026bsd}.}\label{fig:yplot}
\end{figure}

Figure~\ref{fig:yplot}A benchmarks a \emph{spacelike $Y$-basis memory}, the spacetime dual of a $Y$-basis memory experiment. We compare its logical error rate against the spacetime duals of $X$-basis and $Z$-basis memory experiments on the same five-layer central pipe. Because of the spacetime asymmetry of circuit-level noise, the $Z$-basis experiment exhibits substantially lower logical error rates, as its horizontal correlation surface reduces to a pure stability experiment dominated by timelike measurement-error chains~\cite{gidney2022stability}. Since the spacelike $Y$-basis wire carries both the $X$ and $Z$ correlation surfaces simultaneously, we expect $P_Y$ to approach $P_X + P_Z$ at low physical error rates. At $p = 10^{-3}$, shared fault mechanisms and boundary overlap keep $P_Y$ slightly below $P_X + P_Z$ at small distances before converging closely for $d \ge 7$.

Figure~\ref{fig:yplot}B benchmarks a logical $S$ gate, comparing our spatial $Y$-basis block against a side-branch temporal $Y$-basis block~\cite{gidney2024ybasis} on both the $X_L \to Y_L$ and $Z_L \to Z_L$ observables. Our spatial $S$ gate maintains the same effective circuit distance, achieving logical error rates between the unpadded and padded temporal $S$-gate baselines on $X_L \to Y_L$ and similar logical error rates on $Z_L \to Z_L$.

We also examine how the performance of the spatial $Y$-basis block depends on its spatial extension width $w$. Across both the spacelike $Y$-basis memory and the logical $S$ gate, the circuit fault distance scales as $\min(d, w)$ and logical error suppression improves steadily with $w$ until saturating at $w = d$. This behavior contrasts with temporal $Y$-basis blocks, whose logical error rates saturate after roughly $d/2$ rounds~\cite{gidney2024ybasis} because advancing a timelike $Y$ error chain by one round requires two independent measurement errors on an $X$ check and a $Z$ check. Along a spatial axis, a single data-qubit or reset fault advances a spacelike error chain by one column, making the full width $w = d$ necessary to preserve circuit fault distance $d$.
\clearpage

\section{Conclusion}\label{sec:outlook}

In this work, we presented new circuits for measuring extended mixed-basis stabilizers, from which we constructed spatial Hadamard pipes and spatial $Y$-basis blocks for nearest-neighbor hardware under fixed-bulk patch alignment. Together, these constructions remove a key circuit-level obstacle to exploiting Clifford spacetime symmetry in surface-code compilation. We certified the circuit fault distances of both constructions and benchmarked them under circuit-level noise, showing that they preserve the full circuit fault distance and achieve logical error rates comparable to standard lattice-surgery baselines.

These low-overhead spatial primitives unlock compact circuits for near-term experimental demonstrations of fault-tolerant logical computation. For larger computations, they expand the set of primitives available for surface-code compilation, allowing lattice-surgery compilers to trade qubit footprint against circuit depth and reduce overall spacetime volume. As a proof of concept, we incorporate spatial Hadamard pipes and spatial $Y$-basis blocks into the SAT-based lattice-surgery synthesizer \code{LaSsynth}~\cite{tan2024lassynth}. Under fixed external port constraints, this compresses the active logical bounding box of both seven-port $\ket{\mathrm{CCZ}}$-to-$2\ket{T}$ magic-state catalysis~\cite{gidney2019ccz,low2026denser} and a ten-port four-$\ket{T}$ controlled-$(S\otimes S)$ circuit from three temporal layers to two at fixed spatial footprint, cutting the interior bounding-box volume by one third up to tracked measurement-dependent corrections (Fig.~\ref{fig:layouts}). Looking forward, lifting the remaining multi-block composition restrictions will allow future lattice-surgery compilers to synthesize even more compact programs, and we expect our spatial domain-wall circuits to find broader uses across other fault-tolerant code constructions.

\spread{%
  {\centering
   \includegraphics[width=1\linewidth]{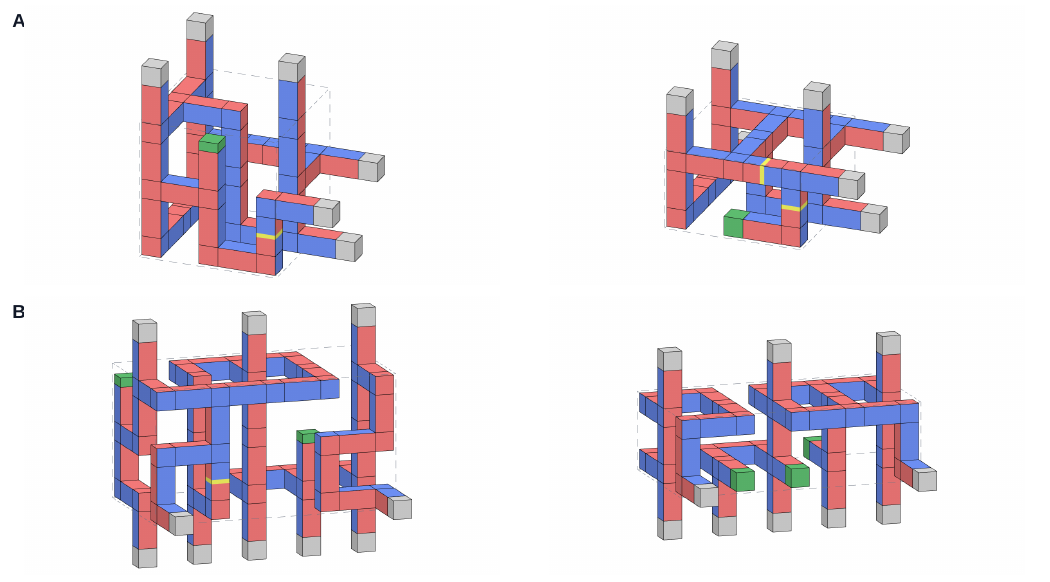}\par}
  \captionof{figure}{\ignorespaces
\code{LaSsynth} layouts for seven-port $\ket{\mathrm{CCZ}}$-to-$2\ket{T}$ magic-state catalysis (A) and a ten-port controlled-$(S\otimes S)$ gate using four $\ket{T}$ states (B), comparing compilations restricted to temporal Hadamard and $Y$-basis operations (left) against those allowing spatial Hadamard pipes and spatial $Y$-basis blocks (right). Fixing the external port locations on the boundary, we test satisfiability to determine the minimal active bounding box, shown by dashed wireframes that shrink from $3\times 3\times 3$ to $3\times 3\times 2$ in (A) and from $5\times 3\times 3$ to $5\times 3\times 2$ in (B). Red and blue denote $X$ and $Z$ boundaries, yellow bands mark Hadamard domain walls, green half-cubes and full cubes represent temporal and spatial $Y$-basis blocks, and gray cubes indicate external ports. All four layouts compile directly into physical circuits with \code{Bloq}~\cite{bloqrepo}.}\label{fig:layouts}}

\section*{Acknowledgments}

The author thanks the TQEC community for helpful discussions about this work. The author developed the initial idea and used the AI models \code{gpt-6.2-astra} and \code{gemini-4-neon} to help design and optimize the circuits and to draft and edit the manuscript. The author takes full responsibility for the contents of this paper.

\normalfont\RaggedRight
\bibliographystyle{unsrtnat}

\end{document}